\documentclass[%
 reprint,
 amsmath,amssymb,
 aps,
]{revtex4-2}

\usepackage{graphicx}
\usepackage{dcolumn}
\usepackage{bm}

\usepackage{blkarray}
\usepackage{graphicx}
\usepackage{amsmath,amsthm, amssymb, float, bm}
\usepackage{placeins}
\usepackage{longtable,tabularx,booktabs}
\usepackage{soul}
\usepackage{tcolorbox}
\usepackage{makecell}
\usepackage{tikz}
\usepackage{tikz-3dplot}
\usepackage{miller}
\usepackage{siunitx}
\usepackage{comment}
\usepackage{booktabs,tabularx}
\usepackage{amssymb}
\usepackage{amsmath}
\usepackage{xcolor}
\usepackage{lineno}
\usepackage{parskip}

\definecolor{C0}{HTML}{1F77B4}
\definecolor{C1}{HTML}{FF7F0E}
\definecolor{C2}{HTML}{2ca02c}
\definecolor{C3}{HTML}{d62728}
\definecolor{C4}{HTML}{9467bd}
\definecolor{C5}{HTML}{8c564b}

\usepackage[version=3]{mhchem} 

\begin{document}

\preprint{APS/123-QED}
\title{A Two-Dimensional Phase-Field Model for Josephson-Junction Fabrication: Grain Morphology, Oxide Growth, and Interface Evolution}

\author{Sourav Ghosh}
\thanks{S.Ghosh et al.}
\email{sourav.ghosh@rmit.edu.au}
\altaffiliation[]{School of Science, RMIT University, Melbourne, 3000, Victoria, Australia}
\author{Jared H Cole}
\email{jared.cole@rmit.edu.au}
\affiliation{School of Science, RMIT University, Melbourne, 3000, Victoria, Australia}
\date{\today}

\begin{abstract}
The performance of Al/AlO$_x$/Al Josephson junctions 
is strongly influenced by grain structure, oxide-thickness 
variations, and nonplanar metal--oxide interfaces. However, 
the fabrication of these devices involves microstructural 
processes operating over multiple length and time scales, 
making their coupled evolution difficult to describe 
computationally. Here, we develop a two-dimensional 
phenomenological phase-field framework that captures the 
successive formation of polycrystalline Al electrodes, 
spatially heterogeneous AlO$_x$ growth, and conformal 
evolution of the top Al electrode within a single evolving 
microstructure. Grain nucleation and inheritance during 
deposition are incorporated together with stage-dependent 
oxide growth and interface evolution. Experimental 
grain-size measurements are used to calibrate the initial 
grain-seeding parameter, while the influence of deposition 
kinetics and mobility anisotropy is systematically 
investigated. The simulations reproduce key qualitative 
features of fabricated junctions, including polycrystalline 
Al morphology, nonuniform oxide thickness, and nonplanar 
metal--oxide interfaces. The model provides a mesoscale 
framework for relating fabrication conditions to junction 
microstructure, with effective model parameters that can 
be further constrained through targeted experimental 
measurements.
\begin{description}
\item[Keywords]
Phase-field modeling, Josephson junctions, Oxide barrier growth, Grain coarsening,  Physical vapor deposition, Mobility anisotropy
\end{description}
\end{abstract}


\maketitle


\section{\label{sec:introduction} Introduction}

Josephson junctions are fundamental building blocks of superconducting electronics and play a central role in superconducting quantum circuits, including quantum processors, sensitive detectors, and superconducting sensors~\cite{Josephson1962,Likharev1979,Clarke2008, Wendin2007,Gu2017}. In the widely used Al/AlO$_x$/Al architecture, Josephson coupling is established through an ultrathin insulating AlO$_x$ barrier separating two superconducting aluminium electrodes. Structural and chemical heterogeneities within the amorphous oxide barrier, including oxygen deficiency, local variations in atomic coordination, and interfacial defects, can contribute to junction-resistance variability, dielectric 
loss, and decoherence~\cite{xkqs-grnd,Cyster2020,Muller2019}. Recent experimental investigations of alternating-bias 
assisted annealing (ABAA) have demonstrated that post-fabrication modification of the oxide barrier can substantially alter the junction resistance, with indications of reduced defect-related losses and improved qubit coherence~\cite{Pappas2024,Wang2026}. These observations highlight the importance of understanding microstructural evolution during junction fabrication, as such understanding is critical for controlling structural defects and mitigating associated loss channels. A typical fabrication 
sequence consists of deposition of a bottom Al electrode, controlled oxidation of its surface to form the tunnel 
barrier, followed by deposition of a top Al electrode. Although the resulting structure is commonly represented as an idealized trilayer, the actual junction is a microstructurally heterogeneous system in which the morphology of the electrodes and metal--oxide interfaces can vary significantly on the nanometer scale.

A particularly important aspect of Al/AlO$_x$/Al junctions is the polycrystalline nature of the aluminium electrodes. During deposition, Al develops a grain structure and a non-planar surface morphology, which subsequently becomes part of the interface on which the oxide barrier forms. Experimental transmission electron microscopy (TEM) study have demonstrated that the oxide barrier is not spatially uniform and that variations in barrier thickness are associated with features of the underlying Al microstructure. In particular, Al grain-boundary grooves have been observed to correlate with local increases in oxide-barrier thickness, while larger Al grains tend to produce a more homogeneous barrier \cite{Nik2016}. Direct measurements of ultrathin AlO$_x$ barriers have likewise demonstrated a finite spatial distribution of barrier thickness rather than an ideally uniform insulating layer \cite{Zeng2015}. By combining electron-tunnelling measurements with transmission electron microscopy, Aref et al.~\cite{Aref2014} further demonstrated that spatial variations in oxide-barrier thickness can contribute to enhanced higher-order tunnelling processes, highlighting the importance of barrier-thickness homogeneity for junction transport properties.These observations indicate that the morphology of the metallic electrode and the subsequent evolution of the oxide cannot be treated independently when describing the formation of the junction.

The microstructural characteristics of the Al/AlO$_x$/Al stack are also strongly dependent on the fabrication conditions. Systematic experimental investigations have shown that deposition temperature, deposition rate, substrate preparation, and other processing conditions affect the grain structure and interface morphology of the Al electrodes and, consequently, the thickness homogeneity of the AlO$_x$ barrier \cite{Fritz2019}. The lower Al electrode is particularly important because its morphology provides the surface on which the tunnel barrier is subsequently formed. Thus, even before considering the electrical properties of a completed Josephson junction, the fabrication process itself establishes a spatially heterogeneous microstructure that can influence the final barrier geometry and uniformity.

These observations motivate the development of computational approaches that describe not only the properties of a completed Josephson junction, but also the evolution of its microstructure during fabrication. Computational investigations of Josephson junctions have traditionally focused on superconducting transport \cite{SimulatingFabricationAlOx2021}, tunnelling, circuit behaviour, and the microscopic properties of the oxide barrier. Atomistic simulations have further provided important insights into the relationship between barrier structure and junction properties. Cyster et al.~\cite{Cyster2020} investigated the influence of oxide density, stoichiometry, and atomic-scale structural heterogeneities on electronic transport through Al/AlO$_x$/Al tunnel junctions. Subsequently, Cyster et al.~\cite{Cyster2021} employed molecular dynamics simulations to explicitly model oxide formation and subsequent Al deposition, revealing self-limiting oxidation, structural heterogeneities, and the formation of low-density regions at the metal--oxide interfaces. Han et al.~\cite{Han2023} further investigated the influence of substrate temperature on the atomic arrangement and morphology of the oxide barrier, highlighting the importance of the lower Al/AlO$_x$ interface. More recently, Bayros et al.~\cite{Bayros2024} demonstrated the influence of incomplete oxidation, pinhole formation, and localized structural weak points on the electronic transport properties of Josephson junctions.

Although these atomistic approaches provide detailed insights into oxide formation, interfacial structure, and defect-mediated transport, their accessible spatial and temporal scales make it computationally challenging to resolve the collective evolution of polycrystalline electrodes, grain-boundary migration, grain coarsening, and the associated metal--oxide interface morphology throughout the fabrication process. A mesoscale model capable of describing these coupled processes would therefore complement existing atomistic investigations and help establish a direct connection between fabrication conditions, electrode microstructure, and the resulting junction morphology \cite{deLeon2021Materials, Liu2023AlAlOx}.

Phase-field modelling provides a suitable mesoscale framework for this purpose because it enables evolving interfaces and complex microstructures to be represented using continuous order parameters without explicitly tracking sharp boundaries. Phase-field methods have been extensively developed for microstructure evolution, including grain growth, solidification, multiphase transformations, and interface motion \cite{Chen2002,Moelans2008,Steinbach1996,Karma1998}. In contrast to atomistic descriptions, phase-field formulations enable the collective evolution of multiple grains and material interfaces to be investigated over larger spatial and temporal scales. Their ability to incorporate thermodynamic driving forces, anisotropic interface kinetics, and mechanical contributions within a common continuum formulation makes them particularly attractive for describing polycrystalline Al deposition, oxide formation on non-planar surfaces, and the morphological inheritance between successive stages of Josephson-junction fabrication.

In the present work, we develop a two-dimensional phase-field methodology for modelling the sequential formation of an Al/AlO$_x$/Al Josephson-junction structure. The primary objective is methodological rather than quantitative: we investigate whether a relatively simple phase-field framework can reproduce the principal morphological features observed experimentally during junction fabrication. In particular, we focus on the development of Al grain morphology, the formation of a spatially varying oxide-barrier, and the evolution of the Al/AlO$_x$ interfaces during sequential processing.

The methodology is developed through three two-dimensional simulation cases representing progressively more realistic descriptions of the fabrication process. The first case establishes a baseline description of Al deposition and grain evolution. The second introduces a non-planar interface and oxide formation to examine the development of oxide morphology on the underlying Al structure. The third extends the framework to the subsequent Al deposition stage and examines the evolution of the upper interface. This progression allows the individual components of the methodology to be introduced and evaluated systematically.

The simulations are intended to provide a qualitative comparison with experimentally observed microstructures rather than a quantitatively calibrated prediction of a particular fabrication process \cite{Oh2025}. Specifically, the model is assessed according to whether it produces Al grain morphologies of the same general character as those observed experimentally and whether the resulting oxide-barrier exhibits spatial thickness variations associated with the underlying surface morphology. Such a qualitative description represents an important first step toward a more comprehensive computational framework for describing the microstructural evolution of Josephson-junction fabrication.

The main contribution of this work is the development of a mesoscale phase-field methodology that integrates the evolution of polycrystalline Al electrodes, spatially heterogeneous oxide formation, and metal--oxide interface morphology within a sequential fabrication framework. Complementary to existing atomistic investigations of oxide formation and barrier structure, the proposed methodology resolves the collective evolution of electrode grains, grain coarsening, and morphological inheritance between successive fabrication stages. By systematically examining the influence of deposition rate and mobility anisotropy on the resulting junction morphology, the present study establishes a microstructural framework for relating fabrication conditions to the structural characteristics of Al/AlO$_x$/Al Josephson junctions and provides a basis for subsequent investigations of defect evolution and junction stability.

\section{Simulation Methodology} \label{sec:method}

\begin{table*}[hbtp]
\centering
\caption{Physical, model, and numerical parameters used in the two-dimensional
phase-field simulations of the Josephson junction.}
\label{tab:jj_parameters}
\begin{ruledtabular}
\begin{tabular}{ll}
\textbf{Parameter} & \textbf{Value} \\
\hline

\multicolumn{2}{c}{\textit{Computational and numerical parameters}} \\
\hline
Computational domain $(N_X \times N_Y$ )
    & $203 \times 103$ \\
Number of Al grains $(N_{\mathrm{grains}}^{\mathrm{Al}})$ 
    & 26 \\
    Grain-seeding parameter ($J_{\mathrm{frac}}$) & 0.85 \\
Phase-field time step for $\eta$ $(\Delta t_{\eta})$ 
    & 0.02 \\
Phase-field time step for $\phi$ $(\Delta t_{\phi})$ 
    & 0.02 \\
Initial seed thickness 
    & 4 \\
Bottom-electrode randomness 
    & 0.45 \\
Top-electrode randomness 
    & 0.45 \\
Bottom reseeding probability 
    & 0.10 \\
Top reseeding probability 
    & 0.10 \\
Relaxation parameter 
    & 1.1 \\
Elastic solver tolerance 
    & $10^{-8}$ \\
Maximum number of elastic-solver iterations 
    & 4000 \\

\hline
\multicolumn{2}{c}{\textit{Physical and phase-field model parameters}} \\
\hline
Deposition-phase-field parameter $\phi_A^{\mathrm{dep}}$ 
    & 0.95 \\
Deposition-phase-field parameter $\phi_B^{\mathrm{dep}}$ 
    & 0.03 \\
Oxide-phase-field parameter $\phi_A^{\mathrm{ox}}$ 
    & 0.4564 \\
Oxide-phase-field parameter $\phi_B^{\mathrm{ox}}$ 
    & 0.5436 \\
Oxide radius parameter $(R_{\mathrm{ox}})$ 
    & 0.45 \\
Al phase-field coupling parameter $(\lambda_{\mathrm{Al}})$ 
    & 0.35 \\
Gradient-energy coefficient $(\kappa_{\eta})$ 
    & 0.9 \\
Double-well potential parameter $(W_{\eta}, W_\phi)$ 
    & 1.0 \\
Gradient-energy coefficient $(\kappa_{\phi})$ 
    & 0.12 \\
Phase-field mobility $(M_{\eta})$ 
    & 1.0 \\
Anisotropic mobility strength 
    & 0.05--0.30 \\

\hline
\multicolumn{2}{c}{\textit{Elastic and material parameters}} \\
\hline
Al elastic constant $(C_{11}^{\mathrm{Al}})$ 
    & $108.0\,\mathrm{GPa}$ \cite{Wachtman1960AlElastic}\\
Al elastic constant $(C_{12}^{\mathrm{Al}})$ 
    & $61.0\,\mathrm{GPa}$ \cite{Wachtman1960AlElastic}\\
Al elastic constant $(C_{44}^{\mathrm{Al}})$ 
    & $28.0\,\mathrm{GPa}$ \cite{Wachtman1960AlElastic}\\
Oxide Young's modulus $(E_{\mathrm{ox}})$ 
    & $150.0\,\mathrm{GPa}$ \cite{Tripp2006Alumina} \\
Oxide Poisson ratio $(\nu_{\mathrm{ox}})$ 
    & 0.25 \cite{Tripp2006Alumina}\\
Oxide eigenstrain $(\epsilon_{\mathrm{ox}})$ 
    & 0.05 \cite{Tripp2006Alumina}\\

\end{tabular}
\end{ruledtabular}
\end{table*}

The microstructural evolution is described using a multiphase-field
formulation in which the local state of the material is represented by
grain-order parameters and composition fields. The grain structure is
described by a set of nonconserved order parameters
$\{\eta_g\}_{g=1}^{N_g}$, where $\eta_g$ represents the local presence
of grain $g$.
The local material state is described by three continuous, 
dimensionless composition fields, $\phi_A$, $\phi_B$, 
and $\phi_C$. The fields $\phi_A$ and $\phi_B$ characterize 
the local Al-rich and oxygen-rich contributions, respectively, 
while $\phi_C$ represents the remaining contribution 
required to satisfy the local composition constraint. 
Each field varies continuously between zero and unity, 
with their relative magnitudes distinguishing the metallic 
Al, AlO$_x$, and interfacial regions. Intermediate values 
allow the transition between different material regions 
to be represented by diffuse interfaces rather than 
explicitly tracked sharp boundaries. These fields are 
phenomenological variables describing the local material 
state rather than directly representing atomic concentrations.
 The total free energy of the system is
written as
\begin{equation}
F
=
F_{\eta}+F_{\phi},
\label{eq:total_free_energy}
\end{equation}
where $F_{\eta}$ and $F_{\phi}$ denote the grain and composition
contributions, respectively. Elastic contributions, when included,
are incorporated into the corresponding free-energy functional.

The grain evolution can be interpreted in terms of an effective
free-energy functional of the form \cite{GHOSH2026116400}
\begin{equation}
F_{\eta}
=
\int_{\Omega}
\left[
f_{\eta}(\{\eta_g\})
+
\frac{\kappa_{\eta}}{2}
\sum_{g=1}^{N_g}
|\nabla\eta_g|^2
\right]\,d\Omega
+
F_{\eta}^{\mathrm{el}},
\end{equation}
where $f_{\eta}$ is a local multiwell free-energy density that favors
the dominance of a single grain order parameter at a given location \cite{Verma2021},
\begin{equation}
f_{\eta}
=
W_{\eta}
\left[
\sum_{g=1}^{N_g}\eta_g^2(1-\eta_g)^2
+
\gamma_{\eta}
\sum_{\substack{g,h=1\\g<h}}^{N_g}
\eta_g^2\eta_h^2
\right],
\label{eq:grain-free-energy}
\end{equation}
where $W_{\eta}$ is the height of the local energy barrier and
$\gamma_{\eta}$ controls the energetic penalty for the simultaneous
presence of different grain order parameters. The first term produces
stable minima corresponding to the grain states, while the second term
penalizes excessive overlap between neighboring grain order
parameters. Together with the gradient contribution in
Eq.~\eqref{eq:eta-evolution}, this formulation provides diffuse grain
boundaries and promotes well-defined polycrystalline domains.
$\kappa_{\eta}$ controls the energetic penalty associated with spatial
gradients, and $F_{\eta}^{\mathrm{el}}$ denotes an optional elastic
contribution. The gradient term provides finite-width grain
boundaries and penalizes abrupt spatial variations of the order
parameters.

The composition fields are described by an analogous effective
functional,
\begin{equation}
F_{\phi}
=
\int_{\Omega}
\left[
f_{\phi}(\phi_A,\phi_B,\phi_C)
+
\frac{\kappa_{\phi}}{2}
\left(
|\nabla\phi_A|^2+
|\nabla\phi_B|^2
\right)
\right]\,d\Omega
+
F_{\phi}^{\mathrm{el}},
\end{equation}
where $f_{\phi}$ defines the preferred local phase states and
$\kappa_{\phi}$ controls the diffuse width of the phase interfaces.
The chemical free-energy density $f_\phi$ is represented by 
a double-well potential,
\begin{equation}
f_\phi(\phi_A,\phi_B,\phi_C)
=
W_\phi\sum_{\alpha=A,B,C}
\phi_\alpha^2(1-\phi_\alpha)^2,
\label{eq:bulk_free_energy_phi}
\end{equation}
where $W_\phi$ controls the height of the energy barrier 
between the preferred local states. The double-well 
potential favors stable bulk states, while the gradient-energy 
contribution governs the formation of diffuse interfaces.
The three composition fields satisfy
\begin{equation}
\phi_A+\phi_B+\phi_C=1
\end{equation}
in occupied regions. The composition constraint provides a convenient
description of the transition between Al-rich, oxide-rich, and
interfacial regions.

The grain-order parameters evolve through an Allen--Cahn-type
relaxation dynamics \cite{Chen2002,Moelans2008},
\begin{equation}
\frac{\partial\eta_g}{\partial t}
=
-M_g
\left[
\frac{\partial f_{\eta}}{\partial\eta_g}
-
\kappa_{\eta}\nabla^2\eta_g
+
\lambda_{\eta}\mathcal{D}^{\mathrm{el}}_g
\right],
\label{eq:eta-evolution}
\end{equation}
where $M_g$ is the effective grain mobility, $\lambda_{\eta}$ is the
strength of the elastic coupling, and
$\mathcal{D}^{\mathrm{el}}_g$ represents the corresponding mechanical
driving contribution. The evolution is advanced explicitly in time,
with the updated order parameters restricted to their physically
meaningful range,
\begin{equation}
0\leq\eta_g\leq1.
\end{equation}

The local grain structure is therefore governed by the competition
between the local multiwell potential, which establishes the preferred
grain states, and the gradient contribution, which controls the
interfacial width and energetic cost of grain boundaries. This
formulation allows grain nucleation, growth, impingement, and
coarsening to emerge during the evolution of the Al electrode.

The composition fields evolve through relaxation terms that depend on
the local phase state, grain structure, and material constraints. The
general evolution equations are written as \cite{cahn1961free}
\begin{equation}
\frac{\partial\phi_A}{\partial t}
=
\mathcal{R}_A
(\phi_A,\phi_B,\phi_C,\{\eta_g\})
+
\lambda_{\phi}\mathcal{D}^{\mathrm{el}}_A,
\end{equation}
and
\begin{equation}
\frac{\partial\phi_B}{\partial t}
=
\mathcal{R}_B
(\phi_A,\phi_B,\phi_C,\{\eta_g\})
+
\lambda_{\phi}\mathcal{D}^{\mathrm{el}}_B,
\end{equation}
with $\phi_C$ determined from the local composition constraint.
The relaxation terms $\mathcal{R}_A$ and $\mathcal{R}_B$ depend on
whether a cell belongs to the Al region or is locked as oxide. In an
occupied Al cell, the target composition ($\phi_i^{target}$, $i\in A, B$) depends on the local grain
order parameters through
\begin{align}
S_{\eta}&=\sum_{g=1}^{N_g}\eta_g^2,\\
\phi_A^{\mathrm{Al,target}}&=0.55+0.40S_{\eta},\\
\phi_B^{\mathrm{Al,target}}&=1-\phi_A^{\mathrm{Al,target}}.
\end{align}
The corresponding relaxation terms are
\begin{align}
\mathcal{R}_A^{\mathrm{Al}}
&=
\lambda_{\mathrm{Al}}
\left[
\phi_A^{\mathrm{Al,target}}-\phi_A
+\kappa_{\phi}\nabla^2\phi_A
\right],\\
\mathcal{R}_B^{\mathrm{Al}}
&=
0.30
\left[
\phi_B^{\mathrm{Al,target}}-\phi_B
+\kappa_{\phi}\nabla^2\phi_B
\right].
\end{align}

In oxide-locked cells, the composition fields relax toward the
prescribed oxide composition. Their relaxation terms are
\begin{align}
\mathcal{R}_A^{\mathrm{ox}}
&=
0.1\left(1-\chi_{\mathrm{ox}}\right)
\left(\phi_A^{\mathrm{ox}}-\phi_A\right)
+\kappa_{\phi}\nabla^2\phi_A,\\
\mathcal{R}_B^{\mathrm{ox}}
&=
0.1\left(1-\chi_{\mathrm{ox}}\right)
\left(\phi_B^{\mathrm{ox}}-\phi_B\right)
+\kappa_{\phi}\nabla^2\phi_B,
\end{align}
where $\chi_{\mathrm{ox}}$ is the oxide diffusion-barrier parameter.
For an unlocked Al cell, the elastic driving terms in the
implementation are
\begin{equation}
\mathcal{D}^{\mathrm{el,Al}}_A
=
-\frac{1}{2}\lambda_{\mathrm{Al}}\lambda_{\mathrm{el}}\,
\frac{\partial F_{\mathrm{el}}}{\partial\phi_C},
\qquad
\mathcal{D}^{\mathrm{el,Al}}_B
=
-\frac{1}{2}(0.30)\lambda_{\mathrm{el}}\,
\frac{\partial F_{\mathrm{el}}}{\partial\phi_C},
\end{equation}
while in an oxide-locked cell they are
\begin{equation}
\mathcal{D}^{\mathrm{el,ox}}_A
=
\mathcal{D}^{\mathrm{el,ox}}_B
=
-\frac{1}{2}\lambda_{\mathrm{el}}\,
\frac{\partial F_{\mathrm{el}}}{\partial\phi_C}.
\end{equation}
Here $\lambda_{\mathrm{el}}$ denotes the elastic-coupling coefficient
used in the numerical implementation. The Laplacian is
two-dimensional,
\begin{equation}
\nabla^2\phi
=
\frac{\partial^2\phi}{\partial x^2}
+\frac{\partial^2\phi}{\partial y^2}.
\end{equation}
The appropriate Al or oxide expressions are selected according to
the local cell state. After each explicit update, $\phi_A$ and
$\phi_B$ are restricted to $[0,1]$ and rescaled if their sum exceeds
unity; $\phi_C$ is then obtained from
$\phi_C=1-\phi_A-\phi_B$. In unoccupied cells, the composition is
reset to the void state.

Within the oxide region, the composition fields are constrained toward
the prescribed oxide state,
\begin{equation}
(\phi_A,\phi_B,\phi_C)
\rightarrow
(\phi_A^{\mathrm{ox}},
 \phi_B^{\mathrm{ox}},
 \phi_C^{\mathrm{ox}}),
\end{equation}
whereas the Al region evolves toward an Al-rich state. The transition
between these states is represented by diffuse phase interfaces rather
than sharp material boundaries.

Once an oxide region has formed, its phase state is retained during
subsequent evolution. This constraint is introduced to preserve the
formed insulating interlayer while allowing the surrounding Al
microstructure to continue evolving.

To account for orientation-dependent grain evolution, the local
interface orientation is obtained from the gradient of each grain
order parameter,
\begin{equation}
\label{eq:21}
\hat{\mathbf{n}}_g
=
\frac{\nabla\eta_g}
{|\nabla\eta_g|+\epsilon},
\end{equation}
where $\epsilon$ is a small regularization parameter. A
grain-dependent orientation vector $\hat{\mathbf{a}}_g$ is assigned
to each grain, and the relative orientation is characterized by
\begin{equation}
c_g=
\hat{\mathbf{n}}_g\cdot\hat{\mathbf{a}}_g.
\end{equation}

Each grain is associated with three prescribed Euler
angles $(\varphi_{1,g},\Phi_g,\varphi_{2,g})$, obtained
from the initial grain configuration. The effective
two-dimensional orientation vector entering the
mobility formulation is constructed as
\begin{equation}
\hat{\mathbf{a}}_g =
\frac{(\sin\Phi_g\cos\varphi_{1,g},\,\cos\Phi_g)}
{\sqrt{\sin^2\Phi_g\cos^2\varphi_{1,g}+\cos^2\Phi_g}}.
\end{equation}
The prescribed grain orientations remain fixed during
microstructural evolution, such that changes in the
orientation population arise from competitive grain
growth rather than explicit crystallographic rotation.

The corresponding orientation-dependent grain mobility in Eq.~\ref{eq:eta-evolution} is represented by 
\begin{equation}
\label{eq:mob_aniso}
M_g=M_\eta M_g^{\mathrm{ani}}
=M_\eta\left[1+A(2c_g^2-1)\right],
\end{equation}
where $M_\eta$ is the reference isotropic mobility
where $A$ controls the strength of the anisotropy. Appropriate bounds
are imposed on the mobility to maintain numerical stability. This
term introduces orientation-dependent growth kinetics and provides a
phenomenological representation of crystallographic effects within
the two-dimensional formulation.

The mechanical response of the evolving microstructure is described
within a small-strain framework. The displacement field is given by \cite{GHOSH2024108513}
\begin{equation}
\mathbf{u}=(u_x,u_y),
\end{equation}
and the strain components are
\begin{equation}
\varepsilon_{xx}
=
\frac{\partial u_x}{\partial x},
\qquad
\varepsilon_{yy}
=
\frac{\partial u_y}{\partial y},
\end{equation}
and
\begin{equation}
\varepsilon_{xy}
=
\frac{1}{2}
\left(
\frac{\partial u_x}{\partial y}
+
\frac{\partial u_y}{\partial x}
\right).
\end{equation}

Mechanical effects are incorporated through an effective
two-dimensional isotropic plane-strain formulation.
The local stress is evaluated as
\begin{equation}
\boldsymbol{\sigma}=
\mathbb{C}:
(\boldsymbol{\varepsilon}-\boldsymbol{\varepsilon}^{*}),
\end{equation}
where $\boldsymbol{\varepsilon}^{*}$ represents the
prescribed local eigenstrain. The corresponding elastic
energy density is given by
\begin{equation}
W_{\mathrm{el}}=
\frac{1}{2}
(\boldsymbol{\varepsilon}-\boldsymbol{\varepsilon}^{*})
:\mathbb{C}:
(\boldsymbol{\varepsilon}-\boldsymbol{\varepsilon}^{*}).
\end{equation}

\begin{figure*}[t]
    \centering
    \includegraphics[width=\textwidth]{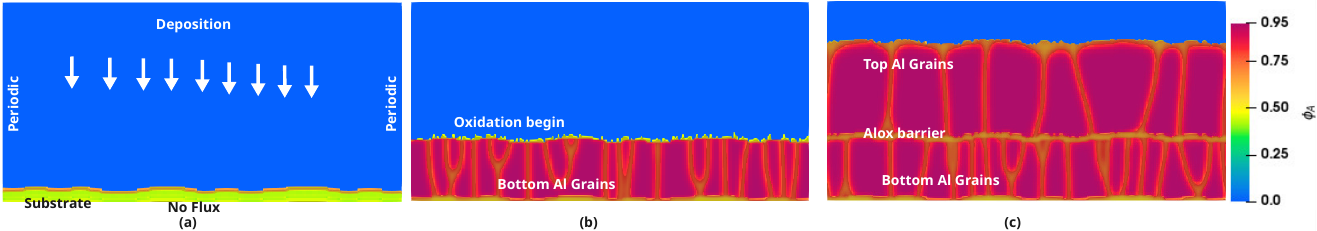}
    \caption{
    Schematic representation of the sequential phase-field
    fabrication procedure used to construct the Al/AlO$_x$/Al
    Josephson junction in a computation domain of size, $203\Delta{x} \times103\Delta{z}$. (a) Initial configuration consisting of the
    substrate and the prescribed surface oxide, with no deposition
    flux applied. The lateral boundaries are treated using
    periodic-like neighbor indexing, while the substrate boundary is
    fixed and the upper boundary remains available for subsequent
    deposition. (b) Bottom Al deposition produces a polycrystalline
    electrode, after which oxidation begins at the exposed
    Al/AlO$_x$ interface. (c) Formation of the AlO$_x$ interlayer is
    followed by deposition of the top polycrystalline Al electrode,
    completing the Al/AlO$_x$/Al junction. The spatially varying
    Al/AlO$_x$ interface and deposition front illustrate how the
    morphology generated at each fabrication stage is inherited by
    the subsequent stage.
    }
    \label{fig:fabrication_sequence}
\end{figure*}

The hydrostatic and von Mises stresses are additionally evaluated to
characterize the local mechanical state,
\begin{equation}
\sigma_{\mathrm{hyd}}
=
\frac{1}{2}
\left(
\sigma_{xx}+\sigma_{yy}
\right),
\end{equation}
and
\begin{equation}
\sigma_{\mathrm{vm}}
=
\sqrt{
\sigma_{xx}^{2}
-\sigma_{xx}\sigma_{yy}
+\sigma_{yy}^{2}
+3\sigma_{xy}^{2}
}.
\end{equation}

The elastic contribution provides a mechanism for coupling
microstructural evolution to the local mechanical state. In the
present formulation, the elastic coupling is kept weak so that the
primary morphological evolution is governed by the phase-field
terms, while the mechanical formulation provides a description of the
associated stress and strain distributions.

\subsection{Sequential fabrication methodology}

The Al/AlO$_x$/Al junction is constructed through a sequential
phase-field procedure that reproduces the principal stages of the
fabrication process. As illustrated schematically in
Fig.~\ref{fig:fabrication_sequence}, the simulation begins with the
substrate and its initial oxide (substrate oxide) layer, followed by deposition of the
bottom Al electrode and subsequent oxide formation. The top Al
electrode is then deposited to complete the junction. The phase
configuration generated at each stage is retained and used as the
initial condition for the subsequent stage, thereby providing a
continuous description of the microstructural evolution throughout
the fabrication sequence.

\vspace{\baselineskip}

\paragraph{\textbf{Initial substrate configuration:}}

The simulation domain is initialized with a fixed substrate region
and a finite-thickness AlO$_x$ barrier at its upper surface. The oxide
defines the initial interface on which the metallic electrode is
subsequently formed. For the nonplanar junction configuration, the
initial oxide surface is allowed to vary along the lateral direction
according to the prescribed surface profile. This provides a
spatially heterogeneous substrate for subsequent Al deposition.

At this initial stage, no material is supplied through the upper
boundary. The substrate is therefore maintained as a fixed region,
while the upper portion of the computational domain remains available
for subsequent deposition. Periodic treatment is applied in the
lateral direction, such that material and phase-field information can
pass continuously across the lateral boundaries. The initial
configuration and boundary conditions are summarized in
Fig.~\ref{fig:fabrication_sequence}(a).

\vspace{\baselineskip}

\paragraph{\textbf{Bottom Al deposition and onset of oxidation:}}

The bottom Al electrode is formed by progressive addition of Al
through the upper deposition boundary. The deposition front advances
toward the substrate as material is incorporated into the growing
electrode.  During this process, the local grain identity of newly 
deposited Al is determined through a stochastic 
grain-inheritance and nucleation procedure. For each 
newly occupied computational cell, the grain-order 
parameters of the neighboring occupied cells are 
examined. The newly deposited material preferentially 
inherits the identity of the neighboring grain with 
the dominant order parameter. Alternatively, with a 
prescribed reseeding probability, a new grain identity 
is assigned to the deposited material. The reseeding 
probabilities are set to 0.10 for the bottom 
and top Al electrodes. This procedure 
allows competitive grain growth and nucleation during 
deposition, resulting in a polycrystalline electrode 
whose morphology subsequently evolves through the 
phase-field dynamics.

The deposition process therefore simultaneously determines the
electrode thickness and its evolving grain morphology. Following
deposition, the grain structure is allowed to relax through the
phase-field dynamics, producing a nonuniform bottom-electrode
microstructure and surface profile.

Once the bottom Al electrode has been established, oxidation is
initiated at its exposed surface. Oxide formation is confined to the
region adjacent to the local Al/AlO$_x$ interface, such that the
initial morphology of the oxide is directly coupled to the
underlying Al surface. This intermediate configuration, in which
the bottom Al grains are established and oxidation has begun, is
shown in Fig.~\ref{fig:fabrication_sequence}(b).

The local oxide-growth probability is described by \cite{Vvedensky1993}
\begin{equation}
P_{\mathrm{ox}}(x,h)=
\min\left[
P_{\max},
\left(P_0+P_1w(x)\right)g(h)
\right],
\label{eq:oxidation_probability}
\end{equation}
where $P_0$ is the baseline oxidation parameter, $P_1$
controls the strength of the spatial modulation,
$P_{\max}$ is the maximum permitted oxidation probability,
and $h$ is the local oxide thickness. The spatial
modulation function $w(x)$ introduces lateral variations
in the oxidation probability and is expressed as \cite{Vvedensky1993}
\begin{equation}
w(x)=\frac{1}{2}
\left[
1+\sin\left(
\frac{2\pi x}{\lambda_1}
+\alpha\sin\left(\frac{2\pi x}{\lambda_2}\right)
\right)
\right],
\label{eq:oxide_waviness}
\end{equation}
where $\lambda_1$ and $\lambda_2$ are the characteristic
wavelengths of the primary and secondary spatial
modulations, respectively, and $\alpha$ controls the
strength of the secondary modulation. The superposition
of these characteristic length scales introduces spatial
heterogeneity in the oxidation probability, while the
normalization ensures that $0\leq w(x)\leq 1$.

\begin{figure*} [hbt!]
    \centering
       
         \includegraphics[width=\textwidth]{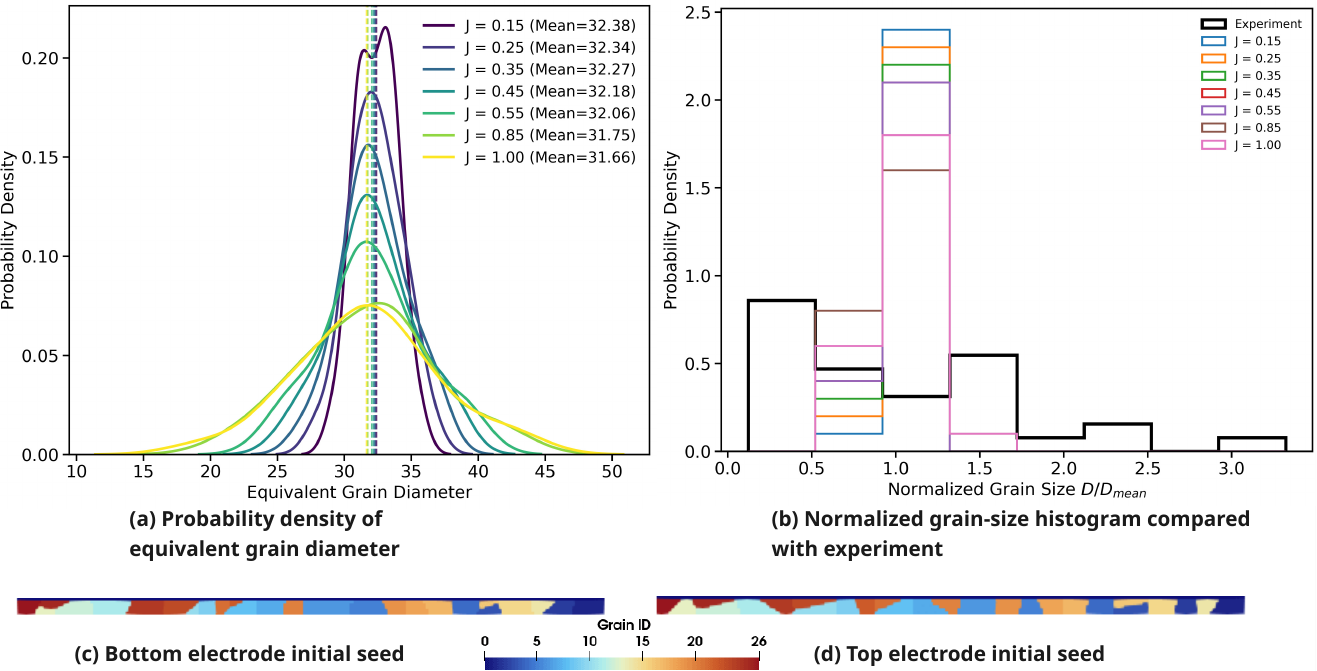}
        \caption{Calibration of the grain-seeding parameter $J_{\mathrm{frac}}$ against the experimentally measured 
grain-size distribution reported by Oh et al.~\cite{Oh2025}. (a) Probability density distributions of the equivalent 
grain diameter for different values of $J_{\mathrm{frac}}$, with vertical dashed lines indicating the corresponding 
mean grain diameters. (b) Comparison of the simulated normalized grain-size histograms, $D/D_{\mathrm{mean}}$, with the experimental distribution. Among the investigated values, $J_{\mathrm{frac}}=0.85$ provides the closest overall 
agreement with the experimental measurements. (c) Initial grain-seed configuration of the bottom Al electrode and (d) initial grain-seed configuration of the top Al electrode. Different colors in (c) and (d) represent distinct grain identities.}
\label{fig:grain_size_calibration}
   
\label{fig:grain_size_calibration}
\end{figure*}
To regulate the local oxide thickness, a dimensionless
weighting function $g(h)$ is introduced as \cite{Vvedensky1993}
\begin{equation}
g(h)=
\begin{cases}
10, & h<h_{\min},\\
0.5, & h_{\min}\leq h<h_{\max},\\
0, & h\geq h_{\max},
\end{cases}
\label{eq:oxide_thickness_weight}
\end{equation}
where $h_{\min}$ and $h_{\max}$ represent the prescribed
lower and upper oxide-thickness thresholds, respectively.
The weighting function enhances the oxidation probability
in locally thinner regions, reduces the probability of
continued oxidation as the local thickness approaches the
upper threshold, and suppresses further oxide formation
once this threshold is reached.

In the present simulations, $P_0=0.60$, $P_1=0.30$,
$P_{\max}=0.98$, $\lambda_1=42$, $\lambda_2=97$, and
$\alpha=0.5$, with the wavelengths expressed in
dimensionless grid units. Oxide formation is implemented
stochastically by comparing the local oxidation probability
with a uniformly distributed random number. The combined
influence of the underlying Al surface morphology, spatial
modulation, and thickness-dependent oxidation probability
therefore produces a finite and spatially heterogeneous
AlO$_x$ interlayer rather than a perfectly planar barrier.

The resulting oxide morphology introduces spatial
variations in the local interface curvature and oxide
thickness, which can influence the subsequent
microstructural evolution of the top Al electrode.
A detailed phenomenological description of the relationship
between oxide-layer waviness, local oxide thickness, and
interface kinetics is provided in
Appendix~\ref{app:oxide_waviness}.

\vspace{\baselineskip}

\paragraph{\textbf{Top Al deposition and completion of the junction:}}
\begin{figure*}[hbt]
    \centering
    \includegraphics[width=\textwidth]{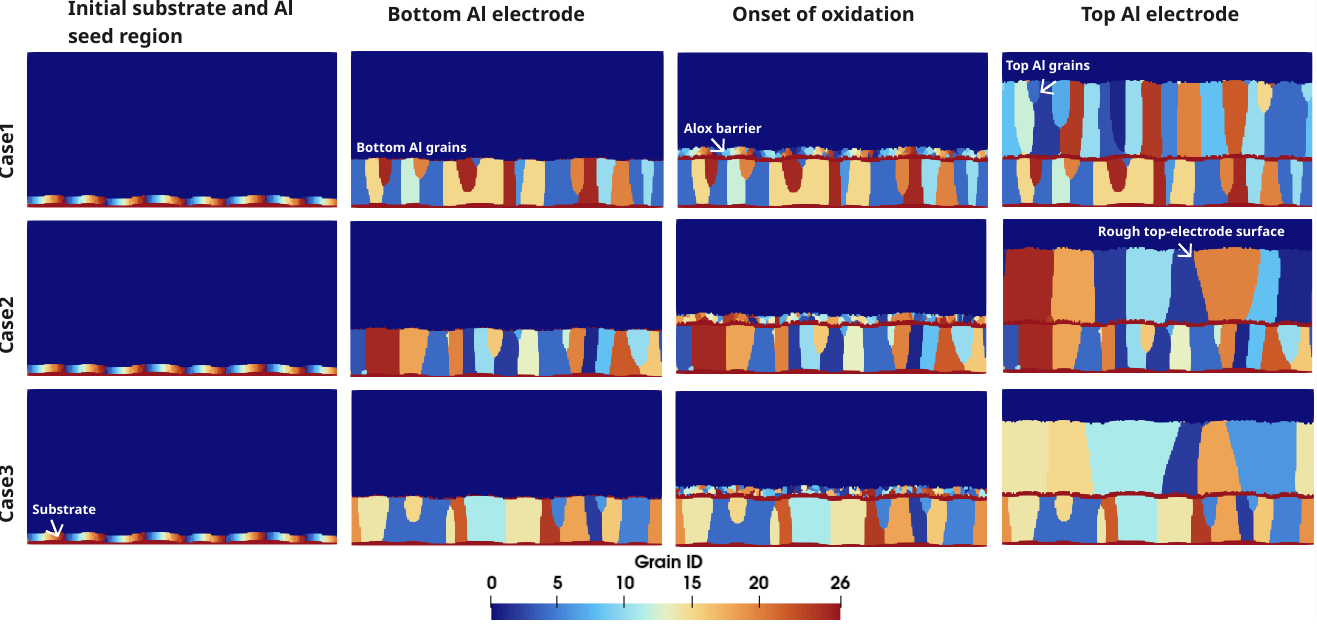}
    \caption{Sequential phase-field construction of the 
Al/AlO$_x$/Al Josephson junction for Cases~1--3. 
The four columns correspond, from left to right, to 
(i) the initial substrate and Al seed configuration, 
(ii) bottom Al electrode deposition, 
(iii) onset of oxidation and AlO$_x$ barrier formation, 
and (iv) top Al electrode deposition. 
The rows represent the three fabrication cases. 
Different colors within the Al electrodes denote 
distinct grain identities. The figure demonstrates 
the morphological inheritance between successive 
fabrication stages, whereby the bottom-electrode 
microstructure influences the local oxide-barrier 
geometry, and the resulting barrier morphology 
provides the surface for top-electrode growth.}
    \label{fig:fabrication_sequence_cases}
\end{figure*}

After formation of the oxide interlayer, the upper Al electrode is
deposited through the upper boundary. Deposition proceeds from the
local AlO$_x$ surface, so that the position of the deposition front
responds to the underlying oxide morphology. The upper electrode
therefore conforms to the nonuniform barrier geometry rather than
being imposed as an initially planar layer.

As in the bottom electrode, grain identities are assigned during
deposition according to the prescribed grain-inheritance and
nucleation rules. The resulting top electrode consequently develops
a polycrystalline structure whose local morphology is coupled to the
geometry of the underlying AlO$_x$ interlayer. The completed
Al/AlO$_x$/Al configuration is shown in Fig.~\ref{fig:fabrication_sequence}(c).

The sequential construction of the three regions is important because
the morphology of each preceding stage is retained when the next
stage is initiated. In particular, the nonuniform surface of the
bottom electrode is transferred to the oxide interface, while the
oxide morphology subsequently determines the local geometry of the
top-electrode deposition. The final junction therefore contains
correlated variations in grain structure, oxide thickness, and
metal--oxide interface morphology.

\begin{figure*} [hbt!]
    \centering
       
         \includegraphics[width=\textwidth]{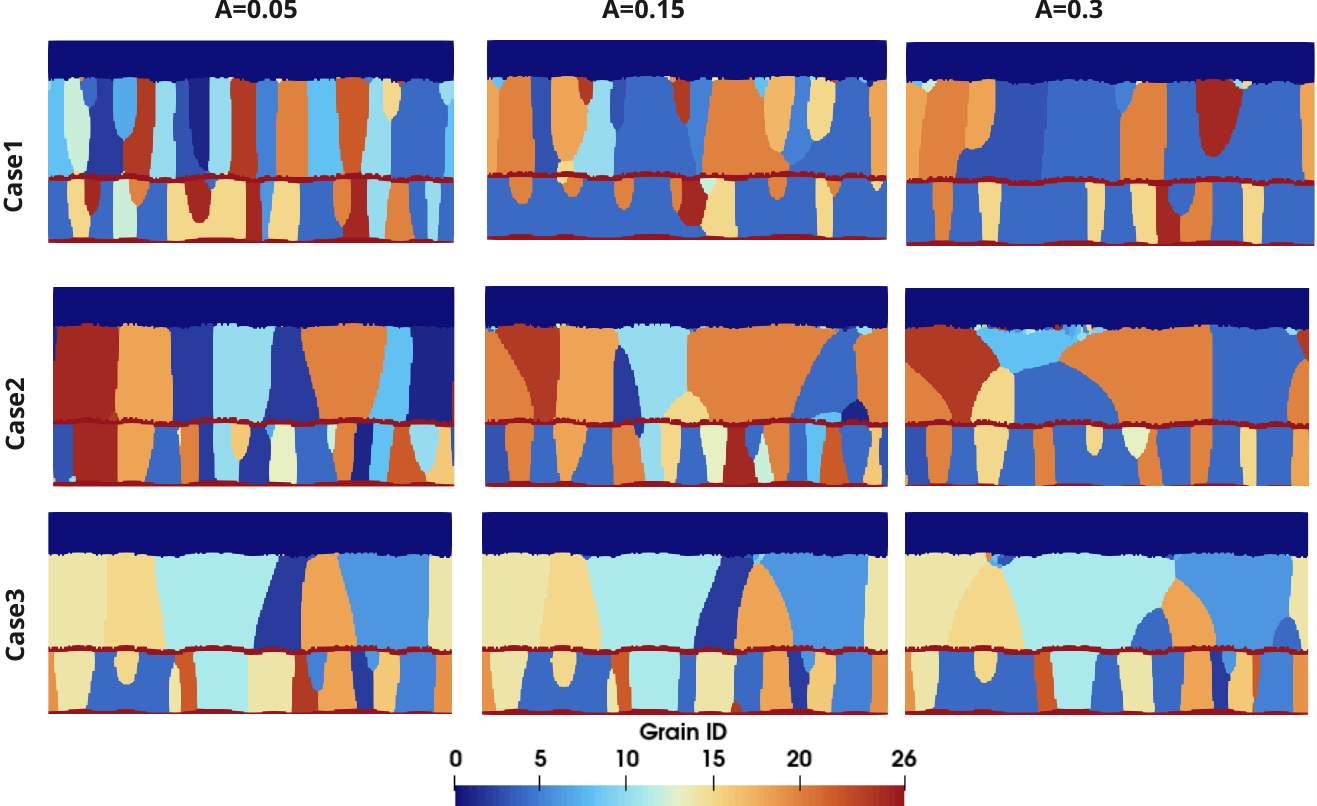}         
         \caption{Two-dimensional grain morphology maps for
the three fabrication configurations (Cases~1--3)
at mobility-anisotropy strengths of $A=0.05$, $0.15$,
and $0.30$. Different colors represent distinct grain
identities. The maps illustrate the influence of the
fabrication configuration and mobility anisotropy on
grain width, grain continuity, and interface morphology.
Compared with Cases~1 and 2, Case~3 exhibits broader,
more continuous grains and fewer localized fragmented
features near the interfaces.} 
\label{fig:ymicrostructure_map}
\end{figure*}

\begin{figure}[t]
    \centering
    \includegraphics[width=\columnwidth]{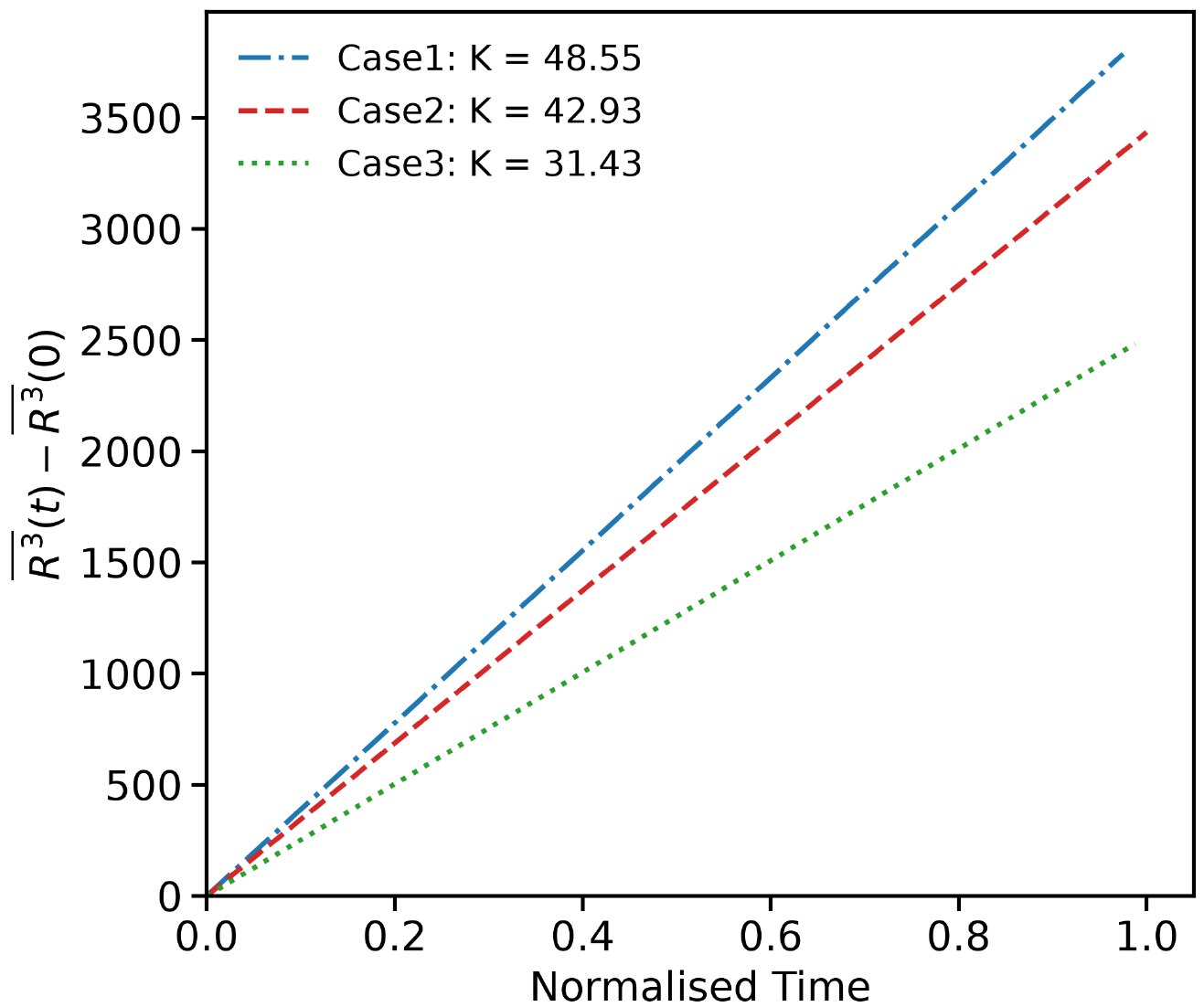}
    \caption{
    Coarsening kinetics for the three representative fabrication
    cases. The quantity
    $\overline{R^3}(t)-\overline{R^3}(0)$ is plotted as a function of
    normalized time. The approximately linear evolution is described
    by Eq.~\eqref{eq:coarsening_rate}, with fitted coarsening-rate
    coefficients $K=48.55$, $42.93$, and $31.43$ for Cases 1, 2, and
    3, respectively. Case 3 exhibits the lowest coarsening rate,
    indicating the slowest microstructural evolution and providing
    the most stable grain configuration among the three cases.
    }
    \label{fig:coarsening_rate}
\end{figure}

\vspace{\baselineskip}

\begin{figure*} [hbt!]
    \centering
       
         \includegraphics[width=\textwidth]{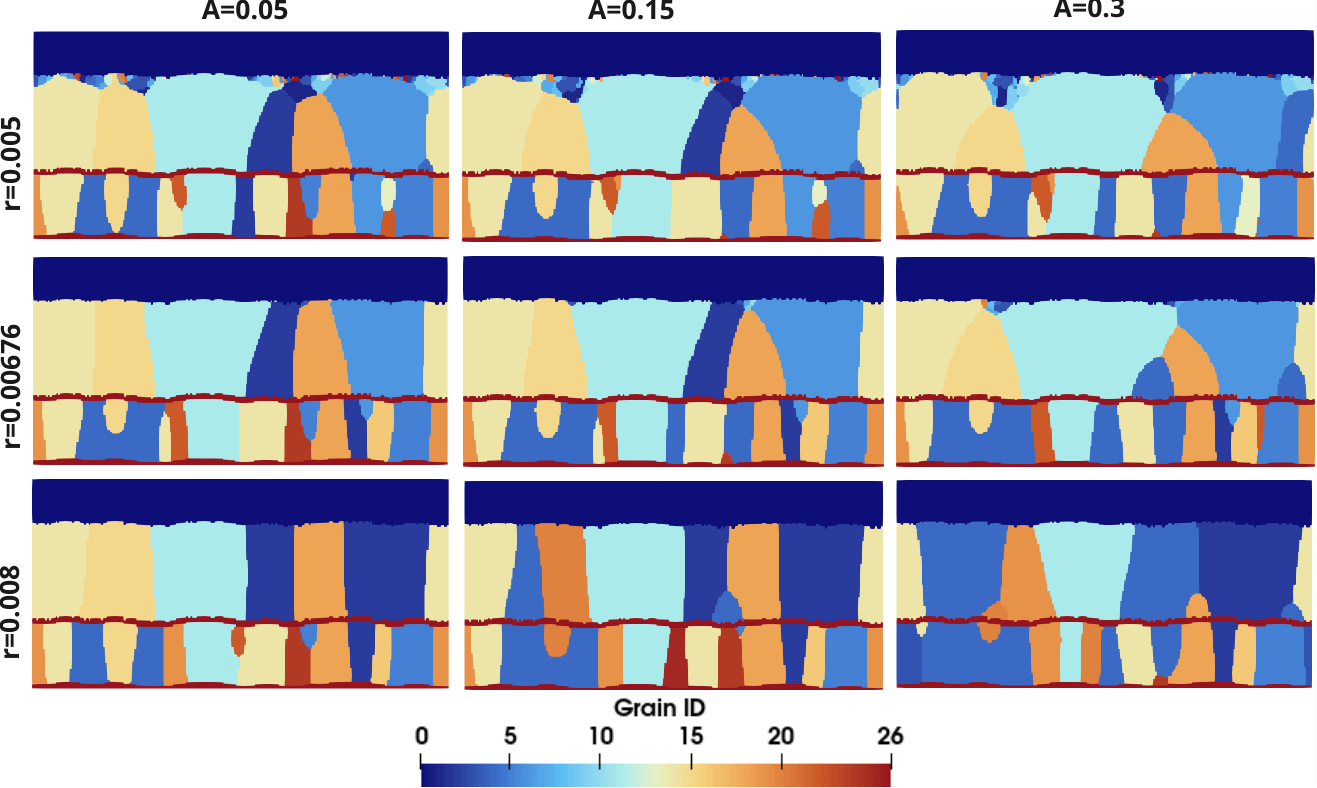}
    \caption{Two-dimensional grain morphology maps showing the dependence of the simulated microstructure on the parameters $A$ and $r$. Columns correspond to $A=0.05$, $0.15$, and $0.3$, while rows correspond to $r=0.005$, $0.00676$, and $0.008$. The color field denotes the grain-identification variable, with distinct colors representing different grains. The maps illustrate the parameter-dependent variations in grain width, morphology, and grain-boundary configuration within the simulated Josephson-junction geometry. }
\label{fig:grain_morphology}
\end{figure*}

\subsection{Boundary conditions and numerical implementation}
\label{sec:numerical_implementation}

The governing phase-field equations are discretized on a uniform
two-dimensional Cartesian grid consisting of $203\times103$ grid
points, using finite-difference approximations for the spatial 
derivatives. The fields are advanced in time using an explicit 
time-integration scheme with dimensionless time-step widths of 
$\Delta t_{\eta}=\Delta t_{\phi}=0.02$. The fabrication sequence 
is implemented by changing the active boundary conditions and 
deposition rules according to the processing stage, while retaining 
the phase-field configuration generated in the preceding stage.

Periodic neighbor indexing is employed in the lateral direction
to avoid artificial discontinuities at the two lateral boundaries,
with
\begin{equation}
i-1 \rightarrow \texttt{im}(i),
\qquad
i+1 \rightarrow \texttt{ip}(i).
\label{eq:periodic_indexing}
\end{equation}
This treatment represents a laterally repeating junction geometry
and permits the evolving interfaces and grains to remain continuous
across the computational boundaries.

\begin{figure*}[t]
    \centering
    \includegraphics[width=\textwidth]{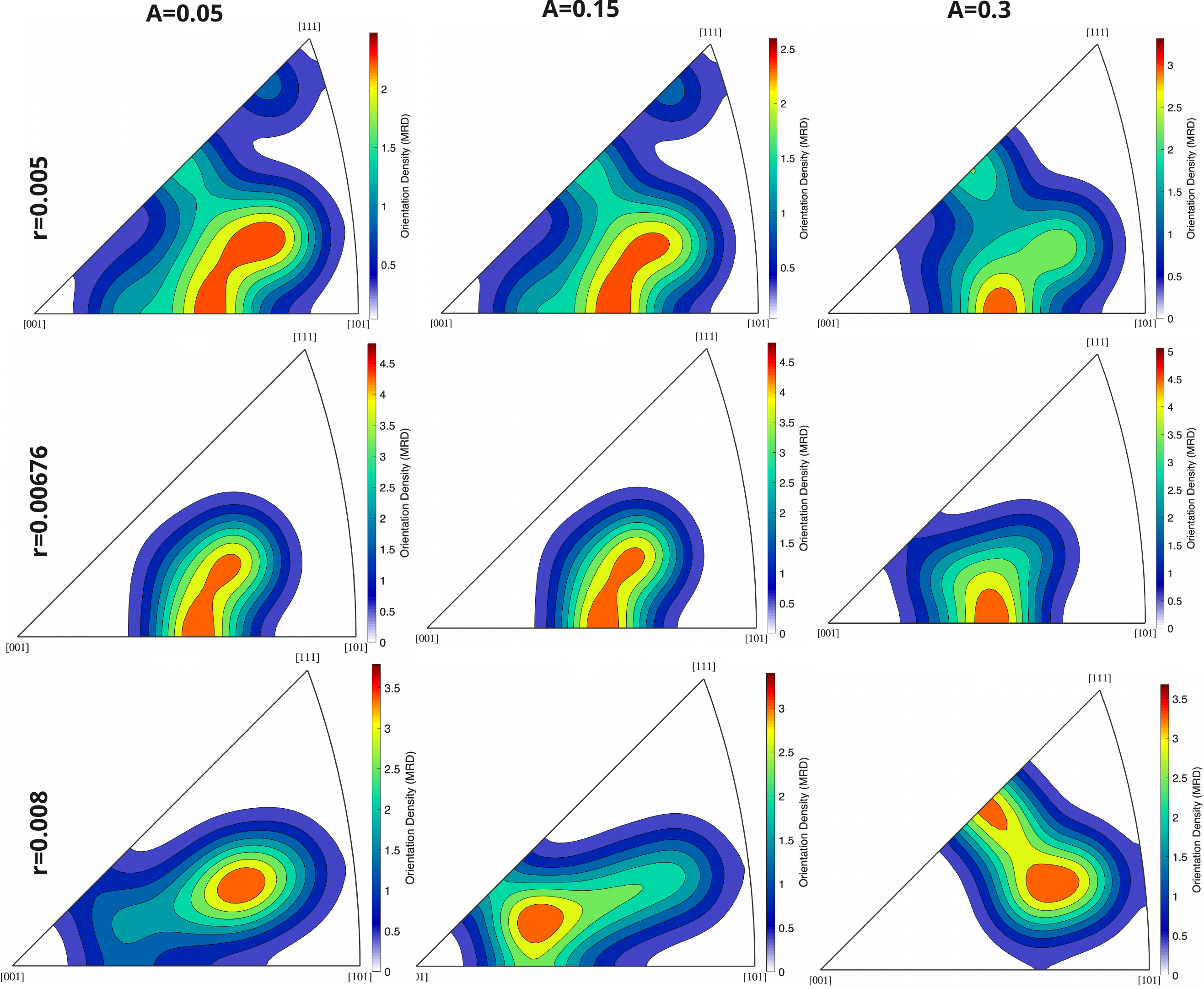}
    \caption{
    Orientation-density distributions for the investigated values of
    the mobility-anisotropy strength and the parameter $r$. Columns
    correspond to $A=0.05$, $0.15$, and $0.30$, while rows correspond
    to $r=0.005$, $0.00676$, and $0.008$. The orientation density is
    expressed in multiples of a random distribution (MRD), with
    unity representing a random orientation population. Increasing
    $A$ modifies the width, symmetry, and location of the
    high-density regions, demonstrating that mobility anisotropy
    influences the crystallographic orientation population in
    addition to the spatial grain morphology.
    }
    \label{fig:orientation_density}
\end{figure*}

The lower boundary is associated with the fixed substrate and initial
oxide configuration and does not permit material deposition through
the substrate. In contrast, the upper boundary is treated as the
active deposition boundary during the Al growth stages. Material is
therefore introduced only during the prescribed deposition intervals,
while the boundary remains inactive during the initial substrate
stage and subsequent relaxation steps.

The dimensionless deposition rate, $r$, is expressed as
\begin{equation}
    r=\frac{n_{\mathrm{dep}}\Delta\tilde{y}}
    {N_{\mathrm{dep}}\Delta\tilde{t}},
    \label{eq:deposition_rate}
\end{equation}
where $n_{\mathrm{dep}}$ is the number of grid points added along 
the deposition direction per deposition event, $N_{\mathrm{dep}}$ 
is the number of phase-field iterations between successive 
deposition events, and $\Delta\tilde{y}$ and $\Delta\tilde{t}$ 
are the dimensionless grid spacing and time-step width, 
respectively. The parameter $r$ therefore controls the competition 
between material deposition and microstructural relaxation. 
The corresponding dimensional deposition rate is given by
\begin{equation}
    v_{\mathrm{dep}}=\frac{l_0}{t_0}r,
    \label{eq:physical_deposition_rate}
\end{equation}
where $l_0$ and $t_0$ are the characteristic physical length 
and time scales, respectively. Experimentally, $v_{\mathrm{dep}}$ 
can be determined from the deposited electrode thickness and 
deposition duration or measured using a quartz crystal 
microbalance. Establishing a quantitative correspondence between 
$r$ and the experimentally measured deposition rate requires 
calibration of the characteristic length and time scales.

After each evolution step, the phase fields are constrained 
to their physically admissible ranges, and the local 
composition constraint is enforced. The boundary conditions 
and material-state constraints are updated according to 
the active fabrication stage.

The proposed phase-field formulation is phenomenological 
in nature, whereby the complex microscopic mechanisms 
associated with Al deposition, grain nucleation, grain-boundary 
migration, and oxide formation are represented through 
effective thermodynamic and kinetic parameters. Rather 
than explicitly resolving individual atomic processes, 
the model describes their collective influence on 
microstructural evolution at the mesoscale. This approach 
allows the influence of individual fabrication parameters 
to be systematically investigated, including those that 
are difficult to isolate experimentally. Available 
experimental measurements~\cite{Oh2025} are used to constrain 
selected model parameters, while further experimental 
characterization provides a pathway toward quantitative 
calibration of the remaining parameters.

\subsection{Model configurations}

Three two-dimensional configurations are investigated to systematically assess the influence of the deposition 
front, spatially heterogeneous oxidation, and geometric coupling between the constituent layers on the resulting 
Josephson-junction morphology. The three configurations are based on the same governing phase-field equations 
for grain evolution and composition relaxation, Eqs.~(6), (8), and (9), but differ in the numerical 
implementation of the deposition and oxidation procedures.

\begin{enumerate}

    \item \textit{Baseline layered model (Case 1):}
    The bottom and top Al electrodes are constructed using a nominally planar deposition front. Oxide 
    formation is introduced following bottom-electrode deposition, with limited geometric coupling between 
    the local electrode morphology and the subsequent deposition front. This configuration provides a 
    reference for assessing the influence of additional morphological mechanisms.

    \item \textit{Rough-oxide model (Case 2):}
    Spatially heterogeneous oxide formation is incorporated through the oxidation probability 
    defined in Eq.~(31). The spatial modulation term $P_1w(x)$ and the local thickness-dependent function 
    $W(h)$ introduce lateral variations in oxide growth. The bottom-electrode deposition accounts for the 
    nonplanar underlying surface, allowing local variations in the electrode and oxide morphology 
    to develop.

    \item \textit{Conformal-growth model (Case 3):}
    In addition to the spatially heterogeneous oxidation introduced in Case 2, the top-electrode deposition 
    algorithm is modified to track the local deposition front. Consequently, the position at which new Al 
    material is introduced depends on the local surface height rather than a globally prescribed deposition 
    plane. This modification allows the upper Al electrode to conform to the spatially varying oxide morphology.

\end{enumerate}

The principal differences between the three configurations therefore arise from the treatment of material addition, spatially heterogeneous oxidation, and local deposition-front tracking, rather than from the underlying phase-field evolution equations.

\section{Results and discussions} \label{sec:results}

We first calibrated the grain-growth model against the 
experimentally measured grain-size distribution of Al 
electrodes in Al/AlO$_x$/Al Josephson junctions reported 
by Oh et al.~\cite{Oh2025}. The calibration was performed 
by varying the dimensionless parameter $J_{\mathrm{frac}}$, 
which controls the degree of spatial randomness in the 
initial grain-seed distribution. Smaller values of 
$J_{\mathrm{frac}}$ produce a more regularly spaced 
distribution of grain seeds, whereas larger values 
introduce greater spatial randomness, resulting in 
a broader distribution of grain sizes.

Figure~\ref{fig:grain_size_calibration} compares the 
simulated probability density functions and normalized 
histograms of the equivalent grain diameter with the 
experimentally measured grain-size distribution reported 
by Oh et al.~\cite{Oh2025}. The results show a systematic 
dependence of both the distribution shape and mean grain 
diameter on $J_{\mathrm{frac}}$. Smaller values produce 
relatively narrow distributions, with grain sizes 
concentrated near the mean, whereas larger values broaden 
the distribution and increase the relative population of 
larger grains. Among the investigated values, 
$J_{\mathrm{frac}}=0.85$ provides the closest agreement 
with the experimental distribution, reproducing both 
the peak location and the overall spread, with a relative 
deviation of only 2.7\% in the mean equivalent grain 
diameter. Accordingly, this value is adopted for all 
subsequent simulations.

Figure~\ref{fig:fabrication_sequence_cases} shows the evolution of
the three representative cases from the initial substrate through
bottom Al deposition, oxide formation, and top Al deposition. Rather
than prescribing the final multilayer structure directly, the
morphology generated at each stage is retained as the initial
condition for the subsequent stage.

The bottom Al deposition produces a polycrystalline electrode with
distinct grain configurations for the three cases. Oxidation then
occurs at the evolving Al surface, producing a finite and spatially
varying AlO$_x$ barrier that inherits the underlying surface
morphology. Subsequent deposition of the top Al electrode follows this
nonplanar oxide interface, resulting in case-dependent grain
morphologies and surface roughness. Case 3 produces comparatively
broader and more continuous grains, whereas Case 2 exhibits a more
pronounced roughness of the top surface.

Figure~\ref{fig:grain_morphology} compares the simulated 
microstructures for the three representative fabrication 
cases over the investigated range of mobility-anisotropy 
strength, $A=0.05$--$0.30$. As introduced in Sec.~II 
[Eqs.~\ref{eq:21}--\ref{eq:mob_aniso}], the parameter $A$ controls the 
orientation dependence of the effective grain mobility 
and consequently influences the grain evolution governed 
by Eq.~(6). Although experimental characterization can 
provide information on grain morphology, crystallographic 
texture, and grain-size distributions, the effective 
mobility-anisotropy parameter employed in the present 
formulation cannot be directly extracted from these 
measurements. The investigated range of $A=0.05$--$0.30$ corresponds 
to a maximum-to-minimum mobility ratio of 
$(1+A)/(1-A)\approx1.11$--$1.86$, allowing the 
microstructural response to progressively stronger 
orientation-dependent growth kinetics to be examined. The phase-field framework, however, allows 
this parameter to be systematically varied to isolate 
the influence of orientation-dependent grain-growth 
kinetics on the resulting microstructure. Each map shows 
the spatial distribution of the grain-identification 
field, with distinct colors representing individual 
grains. The rows correspond to Cases~1--3, while the 
columns correspond to increasing values of $A$. The 
comparison demonstrates how both the fabrication 
configuration and mobility anisotropy influence grain 
morphology, grain continuity, and local interface 
structure.

For Case1, the microstructure is characterized by relatively narrow
grains and pronounced variations in grain-boundary position. Several
regions exhibit fragmented or strongly curved grain structures,
particularly near the lower portion of the deposited layer. Increasing
$A$ modifies the grain-width distribution and promotes a more
continuous morphology, but localized fine-scale features remain.
Case2 produces comparatively broader grains and fewer abrupt
variations than Case1; however, narrow grains and local
irregularities remain visible across the junction.

The microstructure obtained for Case 3 exhibits the most continuous
grain morphology among the three configurations. The grains are
generally broader and extend more continuously through the film
thickness, while the number of narrow, highly curved features is
reduced. The corresponding interfaces also exhibit less pronounced
local waviness. These characteristics are important for the present
junction model because the morphology of the lower Al electrode
provides the geometric template for subsequent AlO$_x$ formation.
Experimental studies of Al/AlO$_x$/Al junctions have shown that grain
size, grain-boundary grooves, and the resulting Al surface morphology
can influence local variations in the oxide-barrier thickness
\cite{Nik2016}. More recent microscopy studies further demonstrate
that the Al electrodes contain columnar grains and that the
Al/AlO$_x$ interfaces are intrinsically nonplanar, with local
variations associated with grain-boundary and interfacial structure
\cite{Liu2023}.

More recent microscopy studies further demonstrate that 
the Al electrodes contain columnar grains and that the 
Al/AlO$_x$ interfaces are intrinsically nonplanar, with 
local variations associated with grain-boundary and 
interfacial structure~\cite{Liu2023}. Fritz 
et al.~\cite{Fritz2019} further demonstrated that 
the grain structure and surface morphology of the bottom 
Al electrode are strongly dependent on the deposition 
conditions and are decisive in determining the thickness 
homogeneity of the subsequent oxide barrier. Under 
optimized deposition conditions, larger lateral Al grains 
and smoother electrode surfaces were obtained, resulting 
in reduced oxide-barrier thickness fluctuations. These 
experimental observations support the physical basis 
of the present phase-field formulation, particularly 
the geometric coupling between the evolving electrode 
microstructure and oxide morphology incorporated in 
Case~3.

The morphological comparison alone, however, does not provide a
sufficient criterion for selecting the representative case. We
therefore additionally evaluate the temporal evolution of the
characteristic grain size through the coarsening rate. For normal
grain growth, the characteristic grain size increases with time as a
consequence of grain-boundary motion and reduction of interfacial
energy \cite{Hillert1965}. Accordingly, a larger coarsening rate
corresponds to a faster evolution of the grain structure and,
consequently, a greater degree of microstructural rearrangement over a
given time interval.

To characterize the effective coarsening kinetics
within the present deposition-coupled phase-field
framework, the evolution of the characteristic grain
radius is analyzed using an empirical cubic growth
relation,
\begin{equation}
 \label{eq:coarsening_rate}
\overline{R}^{\,3}(t)-\overline{R}^{\,3}(0)=Kt,
\end{equation}
where $K$ is the effective coarsening-rate coefficient.
The approximately linear evolution observed in
Fig.~\ref{fig:coarsening_rate} provides a consistent basis
for comparing the relative coarsening kinetics of
the three model configurations over the investigated
time interval. The fitted values are $K=48.55$, $42.93$, and $31.43$ for Cases1, 2, and
3, respectively at $A=0.30$. Thus, Case3 exhibits a substantially lower
coarsening rate than Cases1 and 2.

The lower value of $K$ in Case~3 indicates that its grain
structure evolves more slowly during the simulated time
interval. This slower microstructural evolution is advantageous
for the present application because a stable Josephson-junction
architecture requires the geometric configuration of the Al
electrodes and the associated Al/AlO$_x$ interfaces to remain
relatively resistant to continued microstructural rearrangement.
In particular, excessive grain coarsening can shift grain
boundaries and modify surface grooves, which can subsequently
alter the local oxide morphology. Such a coupling is relevant
to Al/AlO$_x$/Al junctions, where experimentally observed
grain-boundary grooves have been associated with local
variations in oxide-barrier thickness~\cite{Oh2025}.
The spatial variations in oxide-barrier thickness and
metal--oxide interface morphology are particularly relevant
to junction performance, since experimental and atomistic
investigations have demonstrated that local structural
heterogeneities can promote nonuniform tunnelling, localized
conduction channels, and leakage currents~
\cite{Aref2014,Cyster2020,Bayros2024}.

We therefore use the characteristic coarsening-rate 
coefficient, $K$, as an additional criterion for assessing 
microstructural stability, complementing the morphological 
comparison in Fig.~\ref{fig:ymicrostructure_map}. Case~3 exhibits the most continuous 
grain morphology and the lowest coarsening-rate coefficient 
($K=31.43$), compared with $K=48.55$ and $K=42.93$ for 
Cases~1 and 2, respectively. The coarsening-rate coefficient 
for Case~3 is approximately 35\% and 27\% lower than those 
for Cases~1 and 2, respectively, indicating slower grain 
coarsening and reduced microstructural rearrangement over 
the investigated time interval. This combination indicates slower effective grain-boundary
migration and reduced microstructural rearrangement over
the investigated simulation interval.
Accordingly, Case3 is selected as the representative configuration
for the subsequent analysis of oxide morphology, interface evolution,
and deposition-rate dependence.

It should be emphasized that the lower coarsening rate is used here
as a criterion for microstructural stability, rather than as a
direct prediction of improved qubit coherence or device lifetime.
Jin-Su et al.'s experimental work indicates that the relationship between
Al deposition conditions, junction microstructure, and qubit
coherence can involve competing mechanisms \cite{Oh2025}. The present
criterion therefore identifies Case3 as the most stable
microstructural configuration within the simulated parameter space,
while direct device-level performance requires separate experimental
or electrodynamic analysis.

\begin{figure*}[t]
    \centering
    \includegraphics[width=\textwidth]{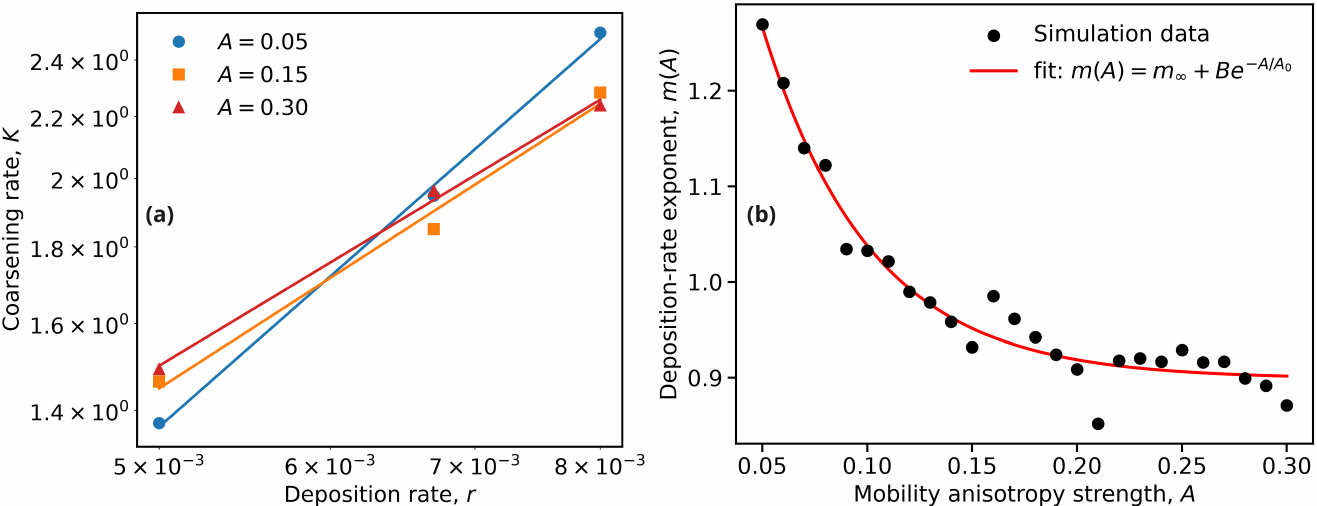}
    \caption{
    Deposition-rate dependence of the characteristic coarsening kinetics. 
    (a) Coarsening rate constant $K$ as a function of the deposition-rate parameter $r$ for different values of the mobility-anisotropy strength $A$. The solid lines represent fits to the power-law relation $K=C(A)r^{m(A)}$. 
    (b) Fitted scaling exponent $m$ as a function of $A$. The decrease in $m$ with increasing $A$ indicates a systematic reduction in the sensitivity of the coarsening rate to the deposition-rate parameter. The solid line represents the exponential relation $m(A)=m_{\infty}+B\exp(-A/A_0)$.
    }
    \label{fig:rate_scaling}
\end{figure*}

Figure~\ref{fig:grain_morphology} summarizes the simulated two-dimensional grain morphology obtained for different combinations of the parameters $A$ and $r$. The microstructure is represented using the grain-identification field, where each color corresponds to a distinct grain. Across the investigated parameter space, the microstructure remains spatially heterogeneous, with grains exhibiting variations in width, aspect ratio, and interfacial morphology.

At the lowest value of $r=0.005$, the microstructure consists of relatively well-defined grains extending across the simulated junction region. For $A=0.05$, several grains retain comparatively broad and continuous morphologies, particularly near the central region of the structure. Increasing $A$ to $0.15$ and $0.3$ produces noticeable changes in the grain boundaries, including variations in grain width and local distortion of the grain morphology. The overall grain topology, however, remains qualitatively comparable across the three values of $A$, indicating that the variation in $A$ primarily modifies the local grain morphology rather than producing a complete restructuring of the microstructure. At $r=0.005$ and $A=0.30$, localized fine grains are  observed near the free surface of the top Al electrode. 
Their formation may arise from the competition between stochastic grain nucleation during deposition and 
orientation-dependent grain-growth kinetics governed by Eqs.~\ref{eq:eta-evolution} and \ref{eq:mob_aniso}. Although such features are 
physically plausible in deposited polycrystalline thin films undergoing competitive grain growth, their 
formation may also be influenced by the prescribed grain-reseeding procedure. Further experimental 
characterization and numerical sensitivity analysis are therefore required to establish their physical origin.

A similar evolution is observed with increasing $r$. At $r=0.00676$, the grains remain predominantly continuous, while the grain boundaries exhibit increased spatial irregularity and changes in the relative widths of neighboring grains. These morphological variations become more apparent at $r=0.008$, where the grain structure exhibits stronger spatial heterogeneity. Several initially broad grains become narrower, whereas neighboring grains occupy a larger fraction of the junction cross-section. This redistribution of grain morphology is accompanied by locally curved and non-planar grain boundaries.

The combined variation of $A$ and $r$ demonstrates that the grain structure is sensitive to both parameters, although their effects are manifested primarily through local morphological rearrangement rather than a complete change in grain topology. For example, at $r=0.008$, increasing $A$ from $0.05$ to $0.3$ results in a visibly different arrangement of the grains, with changes in the widths and shapes of individual grains. These changes are particularly evident near the central interfaces, where neighboring grains exhibit different degrees of lateral extension.

An important feature of the maps is that the grain distribution is not spatially uniform. Even for a fixed combination of $A$ and $r$, grains with substantially different widths coexist within the simulated domain. This heterogeneity is reflected in the nonuniform positions of the grain boundaries and the varying spatial extent of individual grains. Such spatial variations provide a direct measure of the sensitivity of the simulated junction microstructure to the model parameters and establish the microstructural basis for examining subsequent oxide and interface evolution.

Overall, the results demonstrate that variation of $A$ and $r$ systematically modifies the grain morphology within the simulated Josephson-junction geometry. Increasing either parameter does not simply produce a uniform change in grain size; instead, it modifies the local grain widths, boundary positions, and aspect ratios, resulting in a heterogeneous microstructure. This parameter-dependent grain morphology provides the structural starting point for analyzing the subsequent evolution of the oxide and metal--oxide interfaces.

\subsection{Orientation distribution and mobility anisotropy}
\label{sec:orientation_density}

The orientation distributions corresponding to the simulated grain
structures are shown in Fig.~\ref{fig:orientation_density}. The
orientation density is reported in multiples of a random distribution
(MRD), such that a value of unity corresponds to a random
orientation distribution. The columns correspond to the mobility
anisotropy strengths $A=0.05$, $0.15$, and $0.30$, while the rows
show the three investigated values of the parameter $r$,
$r=0.005$, $0.00676$, and $0.008$.

For $r=0.005$, the orientation density is concentrated primarily in
the lower-central region of the inverse-pole figure for all three
values of $A$. At $A=0.05$ and $A=0.15$, the high-density region is
elongated toward the $\langle 111\rangle$ direction, indicating a
preferred orientation component with a relatively narrow angular
spread. Increasing the anisotropy to $A=0.30$ broadens and distorts
this high-density region and produces a less localized orientation
distribution. Thus, the stronger mobility anisotropy permits a wider
range of orientations to contribute to the evolving grain structure.

For $r=0.00676$, the orientation density becomes more compact and is
located closer to the lower-central portion of the stereographic
triangle for $A=0.05$ and $A=0.15$. The distributions for these two
anisotropy strengths remain qualitatively similar, although the
$A=0.15$ case exhibits a slightly broader density envelope. At
$A=0.30$, the distribution spreads more strongly toward the
$\langle 101\rangle$ direction and becomes less symmetric. This
change indicates that the increased orientation dependence of the
grain mobility modifies the relative growth of differently oriented
grains.

For $r=0.008$, the distribution for $A=0.05$ is comparatively
localized around a single dominant orientation component. At
$A=0.15$, the high-density region becomes elongated and develops a
more asymmetric shape. The strongest redistribution is observed for
$A=0.30$, for which the density extends over a substantially larger
portion of the stereographic triangle and contains a broad
high-density region. These changes are consistent with enhanced
orientation selection during grain-boundary motion when the
anisotropic mobility strength is increased.

The orientation-density maps provide a crystallographic
interpretation of the grain-ID maps shown in
Fig.~\ref{fig:ymicrostructure_map}. The grain-ID maps describe the
spatial arrangement and connectivity of individual grains, whereas
the orientation density measures the statistical distribution of
their crystallographic orientations. The results show that changes
in $A$ do not merely alter the geometric appearance of the grains;
they also modify the orientation population that develops during
growth. A more dispersed orientation density is associated with a
broader range of grain-growth directions and can contribute to
changes in grain aspect ratio, boundary curvature, and surface
morphology.

The variation with $r$ further demonstrates that the 
orientation distribution is governed by the competition 
between material deposition and orientation-dependent 
grain-growth kinetics. As defined in 
Eq.~\eqref{eq:deposition_rate}, the parameter $r$ 
controls the relative interval available for 
microstructural relaxation during deposition. 
Consequently, the orientation texture is not determined 
by the mobility-anisotropy strength $A$ alone, but 
also by the deposition kinetics. Although the present 
investigation employs dimensionless deposition rates, 
their relationship to experimentally measured 
deposition rates can be established through the 
characteristic length and time scales introduced in 
Eq.~\eqref{eq:physical_deposition_rate}. In the 
following analysis, the coarsening-rate coefficient 
is used to quantify the temporal evolution of these 
grain structures.

\subsection{Deposition-rate scaling and anisotropy-dependent kinetics}

The parameter-dependent changes in grain morphology shown in Fig.~\ref{fig:grain_morphology} are accompanied by systematic changes in the characteristic coarsening rate. To quantify this dependence, we describe the rate constant $K$ as a function of the deposition-rate parameter $r$ for different values of the mobility-anisotropy strength $A$. As shown in Fig.~\ref{fig:rate_scaling}(a),  the coarsening-rate coefficients 
$K$ obtained from the phase-field simulations were fitted 
to a power-law function of the deposition-rate parameter 
$r$ for each investigated value of the mobility-anisotropy 
strength $A$, following the functional form~\cite{Mullins1989Estimation},
\begin{equation}
    K=C(A)r^{m(A)},
    \label{eq:K_scaling}
\end{equation}
where $C(A)$ is an $A$-dependent prefactor and $m(A)$ is the corresponding scaling exponent. Taking the logarithm of Eq.~\eqref{eq:K_scaling} gives
\begin{equation}
    \ln K=\ln C(A)+m(A)\ln r,
    \label{eq:log_scaling}
\end{equation}
such that $m(A)$ corresponds to the slope of the $\ln K$--$\ln r$ relation,
\begin{equation}
    m(A)=\frac{d\ln K}{d\ln r}.
    \label{eq:m_definition}
\end{equation}

The results in Fig.~\ref{fig:rate_scaling}(a) demonstrate that the coarsening rate increases systematically with increasing $r$ for all values of $A$. However, the rate of this increase depends strongly on the anisotropy strength. For $m>1$, the coarsening rate exhibits a superlinear dependence on $r$, whereas $m\simeq1$ corresponds to an approximately linear dependence. A value of $m<1$ indicates a sublinear response, in which the increase in $K$ becomes progressively weaker with increasing $r$. Thus, the exponent $m$ provides a compact measure of the sensitivity of the coarsening kinetics to the deposition-rate parameter.

A systematic decrease in $m$ is observed with increasing $A$, as shown in Fig.~\ref{fig:rate_scaling}(b). This trend indicates that increasing the mobility-anisotropy strength progressively reduces the sensitivity of the coarsening rate to variations in $r$. In other words, although increasing $r$ continues to enhance the characteristic rate $K$, the magnitude of this enhancement becomes weaker as the anisotropy strength increases. The dependence of the fitted exponent on $A$ can be represented by
\begin{equation}
    m(A)=m_{\infty}+B\exp\left(-\frac{A}{A_0}\right),
    \label{eq:m_A}
\end{equation}
where $m_{\infty}$ denotes the asymptotic value of the exponent at large $A$, $B$ characterizes the magnitude of the anisotropy-dependent correction, and $A_0$ sets the characteristic scale over which $m$ approaches its asymptotic value. The exponential relation (Eq.~\ref{eq:m_A}) is employed as an empiricaldescription of the observed variation of $m(A)$ within
the investigated anisotropy range, rather than as auniversal constitutive relationship.

The systematic evolution of $m(A)$ provides a quantitative connection between the morphological changes observed in Fig.~\ref{fig:grain_morphology} and the resulting kinetics. At weak anisotropy, the coarsening rate retains a stronger dependence on $r$, whereas increasing anisotropy progressively suppresses this sensitivity. This behavior indicates that the deposition-rate dependence cannot be characterized by a single universal scaling exponent; instead, the effective exponent is controlled by the strength of mobility anisotropy. The results therefore establish a coupled dependence of the characteristic coarsening rate on both $r$ and $A$, with anisotropy regulating how strongly changes in the deposition rate are translated into changes in the microstructural evolution.

\section{Conclusions} \label{sec:summary}
Based on a comprehensive analysis of the simulated microstructural
evolution during sequential Al/AlO$_x$/Al Josephson-junction
fabrication, the following conclusions can be drawn:

\begin{enumerate}
    \item A two-dimensional phase-field framework was developed to describe the sequential formation of Al/AlO$_x$/Al Josephson junctions, incorporating Al grain evolution, heterogeneous oxide
    growth, and subsequent deposition of the upper Al electrode within a unified microstructural description.

    \item The simulations produce polycrystalline Al electrodes, a
    nonuniform oxide-barrier, and nonplanar metal--oxide interfaces.
    These qualitative features are consistent with experimentally
    reported junction morphologies. Calibration of the grain-size
    distribution identifies $J_{\mathrm{frac}}=0.85$ as the closest
    match among the tested cases, with a mean grain-diameter
    difference of 2.72\% from the experimental reference.

    \item Among the three model configurations, Case 3 yields the
    most continuous grain morphology and the lowest fitted coarsening
    rate. Its rate constant, $K=31.43$, is about 35\% and 27\% below
    those of Cases 1 and 2, respectively. This identifies Case 3 as
    the most microstructurally stable configuration within the
    simulated parameter space, without implying a direct prediction
    of device coherence or lifetime.

    \item The characteristic coarsening rate increases with the
    deposition-rate parameter $r$, while its sensitivity to $r$
    decreases as the mobility-anisotropy strength $A$ increases. The
    fitted scaling, $K=C(A)r^{m(A)}$, and the observed decrease of
    $m$ with increasing $A$ demonstrate that deposition-rate effects
    depend on the assumed anisotropic kinetics. Quantitative
    predictions will require further calibration against
    experimentally characterized junctions and extension of the
    model to three dimensions.
    \item The combined influence of deposition kinetics
     and mobility anisotropy modifies the grain morphology
      and the relative population of crystallographic
     orientations within the simulated electrodes.
     The orientation-density distributions demonstrate
     that the resulting texture depends on the competition
     between material deposition and orientation-dependent
     grain growth, providing a basis for subsequent
      calibration against experimentally measured
     crystallographic textures.
\end{enumerate}
\noindent
Future work will focus on extending the present framework to three dimensions, quantitative calibration against experimental 
microstructures, and incorporation of more realistic deposition and oxidation kinetics. Further developments will address post-fabrication treatments, particularly alternating-bias assisted annealing (ABAA), by incorporating electric-field-driven 
defect redistribution and its influence on oxide-barrier morphology and tunnelling resistance. These extensions will support the development of predictive phase-field models linking fabrication conditions, microstructural evolution, and electrical properties of Al/AlO$_x$/Al Josephson junctions.

\section{Data Availability}

The data and algorithms from this study are available from the corresponding authors upon reasonable request.

\section{CRediT authorship contribution statement}
\textbf{Sourav Ghosh}: Writing – review \& editing, Writing – original draft, Visualisation, Validation, Software, Methodology, Investigation, Formal analysis, Conceptualisation.
\textbf{Jared Cole}: review \& editing, Supervision, Resources, Software, Investigation, Conceptualisation.

\section{Declaration of competing interest}
The authors declare that they have no known competing financial interests or personal relationships that could have appeared to influence the work reported in this paper.

\section{acknowledgement}
This work was supported by Rigetti Computing and USAFOSR Grant No. FA9550-25-1-0103. Computational resources and services were provided by the National Computational Infrastructure (NCI), which is supported by the Australian Government.

\section{References}
\bibliography{references1}

\appendix
\section{Oxide-layer waviness and its effect on interface evolution}
\label{app:oxide_waviness}

To investigate the influence of oxide-layer morphology on 
microstructural evolution, a spatially varying oxide barrier 
is introduced at the Al/AlO$_x$ interface. The oxide morphology 
is controlled through a prescribed spatial modulation and a 
thickness-dependent oxidation probability, allowing the 
characteristic wavelengths and the degree of modulation to 
be varied independently. The resulting nonuniform oxide 
geometry influences the subsequent evolution of the 
metal--oxide interfaces and the grain structure of the 
deposited Al electrode.

The normalized oxide-layer waviness is described using a 
modulated sinusoidal function, \cite{Vvedensky1993}
\begin{equation}
w(x)=\frac{1}{2}
\left[
1+\sin\left(
\frac{2\pi x}{\lambda_1}
+\alpha\sin\left(\frac{2\pi x}{\lambda_2}\right)
\right)
\right],
\label{eq:oxide_waviness_continuous}
\end{equation}
where $x$ is the lateral coordinate along the interface, 
$\lambda_1$ is the characteristic wavelength of the primary 
waviness, $\lambda_2$ is the wavelength of the secondary 
modulation, and $\alpha$ controls the strength of the 
secondary modulation.

The primary sinusoidal term describes the dominant spatial 
variation, whereas the secondary sinusoidal term introduces 
a spatial modulation of its phase. Consequently, the resulting 
profile contains two characteristic length scales. The offset 
and prefactor in Eq.~\eqref{eq:oxide_waviness_continuous} 
constrain the waviness function to the interval
\begin{equation}
0\leq w(x)\leq 1.
\label{eq:oxide_waviness_bounds}
\end{equation}
The function $w(x)$ is therefore dimensionless and describes 
the relative spatial modulation of the oxide-growth 
probability.

In the numerical implementation, the lateral coordinate is 
discretized as $x_i=i\Delta x$, where $\Delta x$ is the grid 
spacing. The discrete waviness function is consequently 
expressed as
\begin{equation}
w_i=\frac{1}{2}
\left[
1+\sin\left(
\frac{2\pi i\Delta x}{\lambda_1}
+\alpha\sin\left(
\frac{2\pi i\Delta x}{\lambda_2}
\right)
\right)
\right].
\label{eq:oxide_waviness_discrete}
\end{equation}
In the present implementation, the dimensionless grid spacing 
is set to unity, with $\lambda_1=42$, $\lambda_2=97$, and 
$\alpha=0.5$.

The local oxide-growth probability is defined as
\begin{equation}
P_{\mathrm{ox}}(i,h)=
\min\left[
P_{\max},
\left(P_0+P_1w_i\right)g(h)
\right],
\label{eq:oxide_growth_probability}
\end{equation}
where $P_0=0.60$ is the baseline oxidation parameter, 
$P_1=0.30$ controls the strength of the spatial modulation, 
$P_{\max}=0.98$ is the maximum permitted oxidation 
probability, and $g(h)$ is a dimensionless weighting 
function accounting for the local oxide thickness $h$.

The thickness-dependent weighting function is prescribed as
\begin{equation}
g(h)=
\begin{cases}
10, & h<h_{\min},\\
0.5, & h_{\min}\leq h<h_{\max},\\
0, & h\geq h_{\max},
\end{cases}
\label{eq:oxide_thickness_weight}
\end{equation}
where the lower and upper thickness thresholds are given by
\begin{equation}
h_{\min}=
\max\left(1,\left\lfloor h_0-\delta_h\right\rfloor\right),
\label{eq:oxide_min_thickness}
\end{equation}
and
\begin{equation}
h_{\max}=
\left\lceil h_0+\delta_h\right\rceil.
\label{eq:oxide_max_thickness}
\end{equation}
Here, $h_0$ is the nominal oxide thickness and $\delta_h$ 
is the permitted thickness variation, set to one grid spacing 
in the present implementation. All thicknesses in 
Eqs.~\eqref{eq:oxide_min_thickness} and 
\eqref{eq:oxide_max_thickness} are expressed in grid units.

This formulation preferentially promotes oxide formation in 
locally thinner regions while restricting excessive growth 
in thicker regions. The combination of spatial modulation 
and thickness-dependent weighting produces a finite, 
spatially heterogeneous oxide barrier.

For a geometric interpretation of the prescribed waviness, 
an idealized oxide-interface position may be expressed as
\begin{equation}
y_{\mathrm{ox}}(x)=y_0+
A_{\mathrm{ox}}\left[2w(x)-1\right],
\label{eq:oxide_interface_position}
\end{equation}
where $y_0$ is the reference oxide-interface position and 
$A_{\mathrm{ox}}$ is the characteristic amplitude of the 
idealized waviness. Since
\begin{equation}
-1\leq 2w(x)-1\leq 1,
\end{equation}
the interface position is bounded by
\begin{equation}
y_0-A_{\mathrm{ox}}
\leq y_{\mathrm{ox}}(x)
\leq y_0+A_{\mathrm{ox}}.
\label{eq:oxide_interface_bounds}
\end{equation}
The maximum possible peak-to-valley variation is therefore 
$2A_{\mathrm{ox}}$. The actual variation may be smaller 
depending on the wavelengths, modulation strength, and 
spatial discretization. Equation~\eqref{eq:oxide_interface_position} 
provides a geometric representation of the waviness rather 
than a directly imposed interface position in the stochastic 
oxidation algorithm.

The local effective oxide thickness can be represented 
phenomenologically as
\begin{equation}
h_{\mathrm{ox}}(x)=
h_0f_{\mathrm{ox}}(\phi_{\mathrm{ox}},x),
\label{eq:local_oxide_thickness}
\end{equation}
where $h_0$ is the characteristic oxide thickness, 
$\phi_{\mathrm{ox}}$ denotes the local oxide-state 
distribution, and $f_{\mathrm{ox}}$ is a dimensionless 
function describing the spatial variation of the oxide 
barrier. In the numerical implementation, the oxide-state 
distribution is identified using the oxide indicator field.

The corresponding discrete representation is
\begin{equation}
h_{\mathrm{ox},i}=
h_0f_{\mathrm{ox}}(\phi_{\mathrm{ox}},w_i).
\label{eq:local_oxide_thickness_discrete}
\end{equation}
Consequently, the local oxide thickness may vary between 
different lateral positions,
\begin{equation}
h_{\mathrm{ox}}(x_1)\neq h_{\mathrm{ox}}(x_2).
\end{equation}

To interpret the potential influence of this thickness 
variation on interface kinetics, an effective local 
interface mobility may be introduced as
\begin{equation}
\mathcal{M}_i(x)=
\mathcal{M}_0
g_{\mathrm{ox}}\left(h_{\mathrm{ox}}(x)\right),
\label{eq:oxide_dependent_interface_mobility}
\end{equation}
where $\mathcal{M}_0$ is a reference interface mobility 
and $g_{\mathrm{ox}}$ is a dimensionless function 
describing the dependence of interface mobility on local 
oxide thickness. The function $g_{\mathrm{ox}}$ is distinct 
from the oxidation weighting function $g(h)$ introduced 
in Eq.~\eqref{eq:oxide_thickness_weight}.

Within a phenomenological sharp-interface description, 
the normal interface velocity may then be expressed as
\begin{equation}
v_n(x)=\mathcal{M}_i(x)
\left[
\gamma\kappa(x)-\Delta f_{\mathrm{elastic}}(x)
\right],
\label{eq:oxide_interface_velocity}
\end{equation}
where $v_n$ is the normal interface velocity, $\gamma$ 
is the interfacial energy, $\kappa$ is the signed local 
interface curvature, and $\Delta f_{\mathrm{elastic}}$ 
is the elastic free-energy density contribution to the 
local driving force. The signs of the driving-force terms 
are defined consistently with the chosen interface-normal 
and curvature conventions.

In dimensional form, both $\gamma\kappa$ and 
$\Delta f_{\mathrm{elastic}}$ have units of 
$\mathrm{J\,m^{-3}}$, whereas the interface mobility 
$\mathcal{M}_i$ has units of 
$\mathrm{m^4\,J^{-1}\,s^{-1}}$. Thus, the resulting 
normal interface velocity has units of 
$\mathrm{m\,s^{-1}}$.

Defining the local thermodynamic driving force as
\begin{equation}
\mathcal{F}(x)=
\gamma\kappa(x)-\Delta f_{\mathrm{elastic}}(x),
\label{eq:interface_driving_force}
\end{equation}
two interface locations subjected to identical nonzero 
driving forces,
\begin{equation}
\mathcal{F}(x_1)=\mathcal{F}(x_2)\neq 0,
\label{eq:equal_interface_driving_force}
\end{equation}
may exhibit different interface velocities if their local 
mobilities differ:
\begin{equation}
\mathcal{M}_i(x_1)\neq\mathcal{M}_i(x_2)
\quad\Longrightarrow\quad
v_n(x_1)\neq v_n(x_2).
\label{eq:heterogeneous_interface_velocity}
\end{equation}

The influence of oxide-layer waviness on interface evolution 
can therefore be interpreted in terms of two coupled 
contributions. First, the spatially varying oxide morphology 
modifies the local interface geometry and curvature,
\begin{equation}
w(x)\longrightarrow y_{\mathrm{ox}}(x)
\longrightarrow\kappa(x).
\label{eq:geometric_waviness_effect}
\end{equation}
Second, spatial variations in oxide thickness may introduce 
additional kinetic heterogeneity,
\begin{equation}
h_{\mathrm{ox}}(x)
\longrightarrow\mathcal{M}_i(x)
\longrightarrow v_n(x).
\label{eq:kinetic_waviness_effect}
\end{equation}

The prescribed waviness parameters $\lambda_1$, $\lambda_2$, 
and $\alpha$ control the spatial character of the oxidation 
probability, while $h_0$ and $\delta_h$ regulate the 
characteristic oxide thickness and its permitted variation. 
Together, these parameters provide a phenomenological 
representation of nonuniform oxide formation and its 
influence on the subsequent microstructural evolution of 
Al/AlO$_x$/Al Josephson junctions.


\end{document}